\documentclass[11pt,a4paper]{article}

\usepackage[T1]{fontenc}
\usepackage[utf8]{inputenc}
\usepackage{lmodern}
\usepackage{microtype}
\usepackage[margin=2.4cm]{geometry}
\usepackage{amsmath,amssymb,amsthm}
\usepackage{booktabs}
\usepackage{tabularx}
\usepackage{multirow}
\usepackage{xcolor}
\usepackage{graphicx}
\usepackage{caption}
\usepackage{float}
\usepackage{subcaption}
\usepackage{enumitem}
\usepackage{algorithm}
\usepackage{algpseudocode}
\usepackage{tikz}
\usetikzlibrary{arrows.meta,positioning,fit,calc,backgrounds}
\usepackage{pgfplots}
\usepackage{pgfplotstable}
\pgfplotsset{compat=1.18}
\usepackage[colorlinks=true,linkcolor=blue!50!black,citecolor=blue!50!black,urlcolor=blue!50!black]{hyperref}
\usepackage[capitalise,noabbrev]{cleveref}
\makeatletter 
\renewcommand{\theHALG@line}{\thealgorithm.\arabic{ALG@line}}
\makeatother
\hypersetup{pdftitle={Structure-Aware Exact Peeling for the Minimum Birkhoff Decomposition, with a Controlled Test of QAOA Proposals},
  pdfauthor={Karthikeya Machiraju, Sreekuttan L S},
  pdfsubject={QOBLIB-03 Minimum Birkhoff Decomposition},
  pdfkeywords={Birkhoff decomposition, exact peeling, large neighbourhood search, QOBLIB, QAOA}}

\setlist{itemsep=2pt,topsep=4pt}

\definecolor{good}{RGB}{46,125,50}
\definecolor{bad}{RGB}{198,40,40}
\definecolor{accent}{RGB}{25,94,170}
\definecolor{boxgray}{RGB}{110,110,110}

\newtheorem{proposition}{Proposition}

\newcommand{\NBetter}{206}
\newcommand{\NTie}{160}
\newcommand{\NWorse}{9}
\newcommand{\NOpt}{77}
\newcommand{\NInst}{375}
\newcommand{\NFamBetter}{29}
\newcommand{\NFamWorse}{2}
\newcommand{\NFamEqual}{7}
\newcommand{\NFam}{38}
\newcommand{\NAtLeastTie}{366}
\newcommand{\HBetter}{191}
\newcommand{\HTie}{175}
\newcommand{\HWorse}{9}
\newcommand{\NOptReal}{23}

\newcommand{\BBBlocks}{150}
\newcommand{\BBQubitsMin}{6}
\newcommand{\BBQubitsMax}{12}
\newcommand{\BBMeanValid}{3.0}
\newcommand{\BBTwoValid}{83}
\newcommand{\BBMaxValid}{8}
\newcommand{\BBOptRandom}{0.6}
\newcommand{\BBOptXOne}{1.1}
\newcommand{\BBOptXTwo}{15.1}

\newcommand{\BBOptXYTwo}{39.2}
\newcommand{\BBOptUniform}{49.6}
\newcommand{\BBOptAnnealing}{61.7}

\newcommand{\BBAnnVsXYBetter}{137}

\newcommand{\BBAnnVsXYWorse}{13}

\newcommand{\BBXYvsXp}{2\times10^{-26}}
\newcommand{\BBAnnVsXYp}{1\times10^{-20}}
\newcommand{\BBTimeAnn}{0.7}
\newcommand{\BBTimeXYtwo}{12.3}
\newcommand{\BBSpeedup}{18.7}

\newcommand{\SBInst}{40}
\newcommand{\SBAllBetter}{28}
\newcommand{\SBAllEqual}{245}
\newcommand{\SBAllWorse}{47}
\newcommand{\SBAllPairs}{320}

\title{\textbf{Structure-Aware Exact Peeling for the\\Minimum Birkhoff Decomposition,\\with a Controlled Test of QAOA Proposals}}
\author{Karthikeya Machiraju\thanks{Corresponding author: karthikeya@bloq.in} \qquad Sreekuttan L S\thanks{sreekuttan@bloq.in}\\[3pt]
\small Bloq Quantum}
\date{11 December 2026}

\begin{document}
\maketitle

\begin{abstract}
\noindent
We study the Minimum Birkhoff Decomposition problem: writing a doubly stochastic matrix as a convex combination of the fewest permutation matrices.
Our solver builds every decomposition by exact peeling: for sparse matrices, a frequent-value rule that infers likely weights from repeated residual values, with a consistency cost and an \emph{ownership penalty} that excludes cells belonging to other terms; for dense matrices, a max--min rule with a residual tie-break. Large neighbourhood search and exact MILP and CP-SAT models then improve the result.
All \NInst{} QOBLIB-03 decompositions are accepted as exact by the official checker. Against the best published exact entry for each instance on the QOBLIB record as of 10~December 2026, the solver improves on \NBetter{}, ties \NTie{} and is worse on \NWorse{}. On large sparse families it reaches $K=N$, up to 65\% fewer permutations than the best exact entry (100 against 279.9 on B100\_100). These families are built from $N$ weighted permutations, and the frequent-value rule recovers this planted structure from the matrix values alone, so $K=N$ matches the generator size. \NOptReal{} results are proven optimal, and \NOpt{} are proven optimal among integer-weight decompositions.
We also test a QAOA~\cite{farhi2014} sampler that proposes permutations for the small block of rows each peel step leaves ambiguous. Exhaustive enumeration of the same blocks (at most 12 qubits), the ceiling for any sampler, does not improve the solver, so sampling is not the bottleneck at this size, even with a one-step lookahead scorer. At equal CPU time, QAOA in every peel step against no block proposals is better on 21 instances, worse on 42 and tied on 312 (Wilcoxon $p=0.025$); against the board it scores \HBetter{}/\HTie{}/\HWorse{} better/tied/worse. At block level, an XY mixer makes QAOA far more accurate than the X mixer, but simulated annealing is more accurate and faster.
\end{abstract}

\section{Introduction}

A matrix $D\in\mathbb{R}^{n\times n}$ is \emph{doubly stochastic} if its entries are nonnegative and every row and column sums to one. By the Birkhoff--von Neumann theorem~\cite{birkhoff1946,vonneumann1953}, every such matrix is a convex combination of permutation matrices,
\begin{equation}
D=\sum_{k=1}^{K}\lambda_k P_k,\qquad \lambda_k>0,\quad \sum_{k=1}^{K}\lambda_k=1 .
\label{eq:bvn}
\end{equation}
The \emph{Minimum Birkhoff Decomposition} (MBD) asks for the smallest $K$. The problem is NP-hard~\cite{dufosse2016,kulkarni2017}. It arises in switch scheduling~\cite{chang2000,valls2020}, where each permutation is a switch configuration and $K$ counts reconfigurations.

The Quantum Optimization Benchmarking Library (QOBLIB)~\cite{qoblib} includes MBD as problem class~03, with \NInst{} instances, a public record of submitted solutions, and an official checker. Entries come from classical solvers (integer programs solved with CPLEX or Gurobi, Frank--Wolfe variants, greedy peeling) and from quantum and hybrid methods. These include QAOA-based column sampling~\cite{pennington2025} run on IBM Quantum hardware.

This paper makes four contributions:
\begin{enumerate}
\item \textbf{Sparse peeling.} An exact peeling rule for sparse matrices that infers likely weights from repeated residual values and adds two costs: one that favours consistent cells and one that excludes cells owned by other terms. It recovers decompositions with $K=N$ on the sparse families up to $N=100$, where the best published exact entries use about $2.8\times$ more permutations.
\item \textbf{Dense peeling and improvement.} A max--min rule with a residual tie-break for dense matrices, combined with large neighbourhood search and exact models. Together they beat the best exact entry on the dense families from $N=7$ to $N=100$.
\item \textbf{A controlled test of block samplers.} A QAOA sampler integrated into every peel step, compared at equal CPU time with classical samplers and with exhaustive enumeration of the same blocks, plus a block-level benchmark of X and XY mixers against classical samplers. The test shows that sampling is not the bottleneck at this block size.
\item \textbf{An audit of the benchmark record.} All 1{,}263 published QOBLIB-03 solutions re-scored for size and exactness.
\end{enumerate}

\section{Related work}
\label{sec:related}

\paragraph{Birkhoff--von Neumann decompositions.} Birkhoff's constructive proof yields the classical peeling algorithm: repeatedly subtract a multiple of a permutation matrix supported on the positive entries. Brualdi~\cite{brualdi1982} studied the number of permutation matrices such representations use and constructed matrices attaining the bounds. Dufoss\'e and U\c{c}ar~\cite{dufosse2016} showed that finding a decomposition with the fewest permutation matrices is NP-hard and analysed a greedy heuristic that, at every step, peels the permutation whose smallest entry is largest. Dufoss\'e, Kaya, Panagiotas and U\c{c}ar~\cite{dufosse2018} studied further heuristics of the Birkhoff family. Kulkarni, Lee and Singh~\cite{kulkarni2017} studied the minimum decomposition from the approximation-algorithm side. Our dense rule (\cref{sec:method}) is the greedy max--min heuristic with an added residual tie-break, embedded in a search that revisits its choices; our sparse rule replaces the max--min criterion by one that infers the generating weights from repeated values.

\paragraph{Switch scheduling.} Chang, Chen and Huang~\cite{chang2000} built input-buffered crossbar switches that serve a traffic rate matrix through its Birkhoff--von Neumann decomposition, so the number of permutations is the number of switch configurations. Valls, Iosifidis and Tassiulas~\cite{valls2020} revisited the decomposition for high-speed circuit switches, where reconfiguration is costly, and proposed a Frank--Wolfe method (Birkhoff+) that approximates the matrix with few permutations. Approximate decompositions of this kind correspond to QOBLIB's approximate category; our method targets exact decompositions.

\paragraph{QOBLIB and quantum approaches.} The Quantum Optimization Benchmarking Library~\cite{qoblib} collects ten problem classes chosen to be hard for current classical and quantum methods, with a public record of submissions; minimum Birkhoff decomposition is class~03. Pennington et~al.~\cite{pennington2025} extend the decomposition to arbitrary graphs and combine an extended fully-corrective Frank--Wolfe method (E-FCFW) with a QAOA sampler that proposes matchings; several QOBLIB-03 entries come from this line of work. Liaqat et~al.~\cite{liaqat2026} scale the E-FCFW and QAOA pipeline with spectral graph partitioning and greedy repair to a 1{,}354-node power-grid case on IBM processors. QAOA was introduced by Farhi, Goldstone and Gutmann~\cite{farhi2014}; the quantum alternating operator ansatz~\cite{hadfield2019} generalises its mixer, and XY mixers~\cite{wang2020} preserve one-hot constraints such as ours. Unlike these works, we use QAOA only to propose candidates inside an exact peeling step and compare it against classical samplers and exhaustive enumeration on identical blocks.

\paragraph{Algorithmic components.} We use the Hungarian algorithm~\cite{kuhn1955} for assignments, large neighbourhood search~\cite{shaw1998} for improvement, HiGHS~\cite{highs} and CP-SAT~\cite{ortools} for exact models, simulated annealing~\cite{kirkpatrick1983} as a classical sampler, and the Wilcoxon signed-rank test~\cite{wilcoxon1945} for paired comparisons.

\section{Problem and benchmark}

\subsection{Integer formulation}
Each QOBLIB-03 instance stores an integer matrix $M\in\mathbb{Z}_{\ge 0}^{n\times n}$ whose rows and columns all sum to a scale $s$; the doubly stochastic matrix is $D=M/s$. A decomposition is a list of pairs $(w_k,P_k)$ with positive integer weights $w_k$ and permutation matrices $P_k$ such that
\begin{equation}
M=\sum_{k=1}^{K} w_k P_k,\qquad \sum_k w_k=s .
\end{equation}
Integer weights make every decomposition checkable in exact arithmetic. The official checker reports the normalised error
\begin{equation}
\varepsilon=\frac{1}{n^2s^2}\sum_{i,j}\bigl(M_{ij}-\hat M_{ij}\bigr)^2 ,
\end{equation}
where $\hat M$ is the reconstruction. QOBLIB accepts \emph{exact} entries ($\varepsilon=0$) and \emph{approximate} entries ($\varepsilon\le 10^{-5}$). Approximate entries can use fewer permutations than any exact decomposition, so we compare our exact results primarily with the best exact entry for each instance.

\subsection{Instance families}
\Cref{tab:families} summarises the benchmark. Instances are generated by summing random weighted permutations: $N$ of them for the \emph{sparse} families and $N^2$ for the \emph{dense} ones. The generating permutations are stored in the instance files. Our solver never reads them. We use their count only as an upper bound for reporting.

\begin{table}[t]
\centering
\caption{QOBLIB-03 instance families. Ten instances per size, except B100\_10000 (five).}
\label{tab:families}
\begin{tabular}{@{}lllr@{}}
\toprule
Family & Sizes $N$ & Construction & Instances \\
\midrule
Sparse, B$N$\_$N$ & 3--16, 24, 32, 48, 64, 100 & sum of $N$ weighted permutations & 190 \\
Dense, B$N$\_$N^2$ & 3--16, 24, 32, 48, 64, 100 & sum of $N^2$ weighted permutations & 185 \\
\bottomrule
\end{tabular}
\end{table}

\section{Method}
\label{sec:method}

\subsection{Architecture}
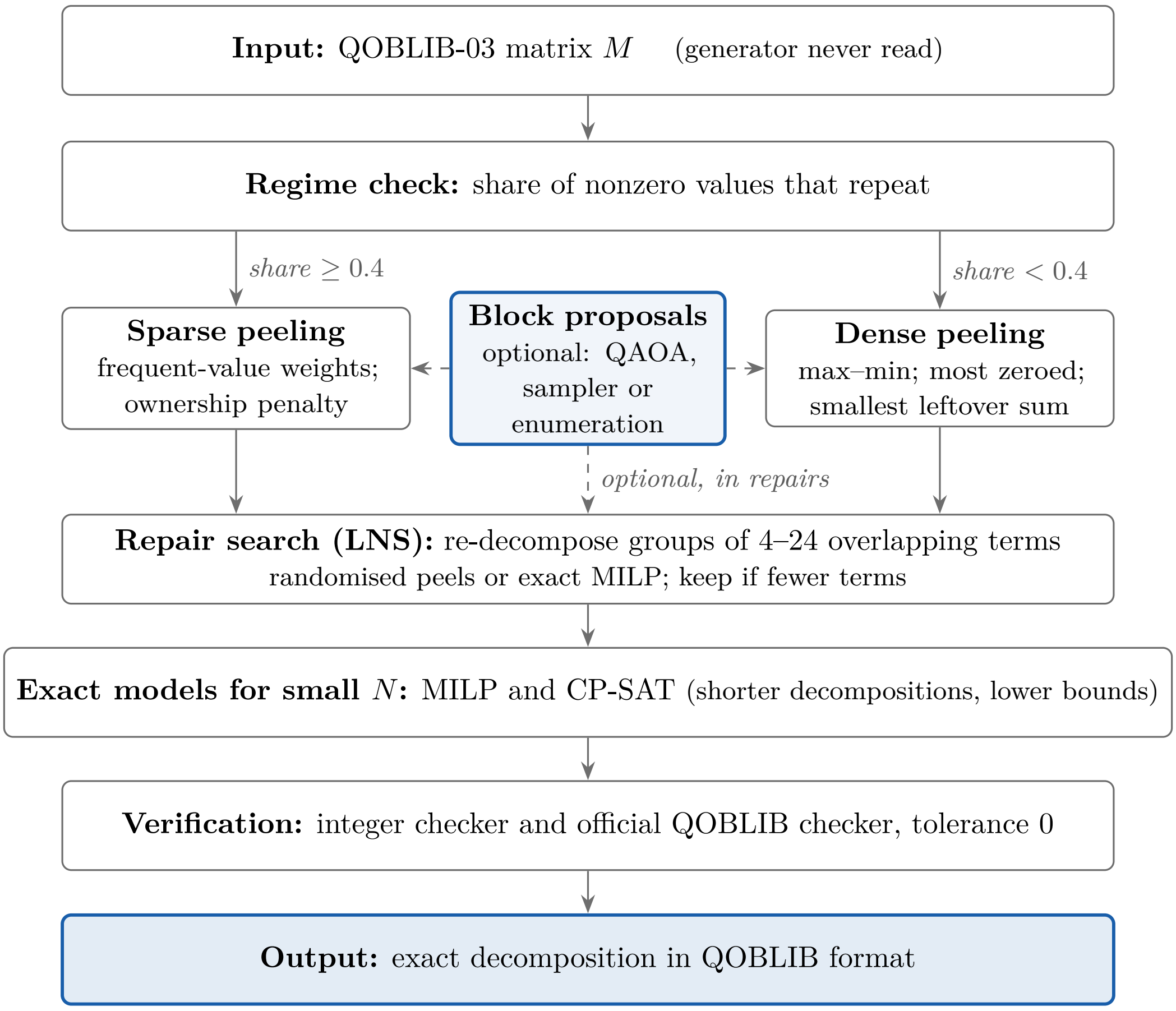
\begin{figure}[t]
\centering
\begin{tikzpicture}[
  font=\small,
  box/.style={draw=boxgray, rounded corners=3pt, align=center, minimum height=1.05cm, inner sep=4pt, line width=0.6pt},
  qbox/.style={box, draw=accent, line width=1.1pt, fill=accent!6},
  outbox/.style={box, draw=accent, line width=1.1pt, fill=accent!12},
  arr/.style={-{Stealth[length=2.2mm]}, draw=boxgray, line width=0.6pt},
  lab/.style={font=\footnotesize\itshape, text=black!65}
]
\node[box, minimum width=12.4cm] (in) at (6.2,0) {\textbf{Input:} QOBLIB-03 matrix $M$ \quad {\footnotesize (generator never read)}};
\node[box, minimum width=12.4cm] (reg) at (6.2,-1.6) {\textbf{Regime check:} share of nonzero values that repeat};
\node[box, minimum width=4.1cm, text width=3.8cm] (sp) at (2.05,-3.75) {\textbf{Sparse peeling}\\[1pt]\footnotesize frequent-value weights;\\ ownership penalty};
\node[qbox, minimum width=3.2cm, text width=2.95cm] (q) at (6.2,-3.75) {\textbf{Block proposals}\\[1pt]\footnotesize optional: QAOA,\\ sampler or enumeration};
\node[box, minimum width=4.1cm, text width=3.8cm] (de) at (10.35,-3.75) {\textbf{Dense peeling}\\[1pt]\footnotesize max--min; most zeroed;\\ smallest leftover sum};
\node[box, minimum width=12.4cm] (lns) at (6.2,-6.0) {\textbf{Repair search (LNS):} re-decompose groups of 4--24 overlapping terms\\ \footnotesize randomised peels or exact MILP; keep if fewer terms};
\node[box, minimum width=12.4cm, below=0.5cm of lns] (ex) {\textbf{Exact models for small $N$:} MILP and CP-SAT \footnotesize (shorter decompositions, lower bounds)};
\node[box, minimum width=12.4cm, below=0.5cm of ex] (ver) {\textbf{Verification:} integer checker and official QOBLIB checker, tolerance 0};
\node[outbox, minimum width=12.4cm, below=0.5cm of ver] (out) {\textbf{Output:} exact decomposition in QOBLIB format};
\draw[arr] (in) -- (reg);
\draw[arr] (reg.south -| sp.north) -- node[lab, right] {share $\ge 0.4$} (sp.north);
\draw[arr] (reg.south -| de.north) -- node[lab, right] {share $< 0.4$} (de.north);
\draw[arr, dashed] (q) -- (sp);
\draw[arr, dashed] (q) -- (de);
\draw[arr] (sp.south) -- (sp.south |- lns.north);
\draw[arr] (de.south) -- (de.south |- lns.north);
\draw[arr, dashed] (q.south) -- node[lab, right] {optional, in repairs} (lns.north);
\draw[arr] (lns) -- (ex);
\draw[arr] (ex) -- (ver);
\draw[arr] (ver) -- (out);
\end{tikzpicture}
\caption{Solver architecture. Dashed arrows mark the optional block-proposal source (QAOA, a classical sampler or exhaustive enumeration), studied in \cref{sec:samplers}. The classical scorer always chooses, so every path ends in an exact decomposition.}
\label{fig:arch}
\end{figure}

\Cref{fig:arch} shows the pipeline. A regime check sends each matrix to one of two exact peeling rules. The best start from a short portfolio of peels is improved by large neighbourhood search (LNS). Exact models handle small instances and provide lower bounds. Every output is verified twice before it is reported. Each peel step can also take extra \emph{block proposals}: from a QAOA sampler, a classical sampler or exhaustive enumeration. The main results use no block proposals; \cref{sec:samplers} measures what they add.

\subsection{Exact peeling}
All decompositions are built by peeling (\cref{alg:peel}). At each step the solver chooses a weight $w$ and a permutation $P$ supported in $\{(i,j): R_{ij}\ge w\}$ and subtracts $wP$ from the residual $R$.

\begin{proposition}
Peeling always terminates with an exact decomposition.
\end{proposition}
\begin{proof}
After each step, $R$ remains a nonnegative integer matrix with equal row and column sums $s-\sum w_k$. By Birkhoff's theorem, any nonzero such matrix contains a permutation in its support, so a valid step always exists. Each step lowers the common row sum by $w\ge 1$, so the loop ends after finitely many steps with $R=0$.
\end{proof}

\noindent Quality therefore depends only on the choice of $(w,P)$. We use two rules.

\begin{algorithm}[t]
\caption{Exact peeling with proposal generators}
\label{alg:peel}
\begin{algorithmic}[1]
\Require integer matrix $M$ with equal row and column sums; proposal generators $\mathcal{G}$ (classical and QAOA)
\State $R\gets M$; \ $\mathcal{D}\gets[\,]$
\While{$R\neq 0$}
  \State $\mathcal{C}\gets\bigcup_{g\in\mathcal{G}} g(R)$ \Comment{candidate pairs $(w,P)$ with $R_{i,P(i)}\ge w$}
  \State $(w^\ast,P^\ast)\gets\arg\max_{(w,P)\in\mathcal{C}}\ \mathrm{score}(R,w,P)$ \Comment{classical scorer}
  \State $R\gets R-w^\ast P^\ast$; \ append $(w^\ast,P^\ast)$ to $\mathcal{D}$
\EndWhile
\State \Return $\mathcal{D}$ \Comment{exact by construction}
\end{algorithmic}
\end{algorithm}

\paragraph{Sparse matrices: frequent-value peeling.}
In a sparse instance, an entry covered by a single generating term equals that term's weight, so the most frequent residual values are likely weights. Let $W$ be the set of residual values occurring at least twice, after removing values that are the sum of two smaller elements of $W$ (unless frequent): overlapping terms repeat their sums, which would otherwise pose as weights. Let $W_2$ be the pairwise sums of $W$. For a candidate weight $w\in W$, the Hungarian algorithm~\cite{kuhn1955} minimises $\sum_i c_{i,P(i)}$ with
\begin{equation}
c_{ij}=\begin{cases}
\infty & R_{ij}<w\\
0 & R_{ij}=w\\
0.3 & R_{ij}-w\in W\\
0.6 & R_{ij}-w\in W_2\\
1 & \text{otherwise}
\end{cases}
\;+\;2\cdot\mathbb{1}\bigl[R_{ij}\in W,\ R_{ij}\neq w\bigr]
\;+\;\mathbb{1}\bigl[R_{ij}\in W_2,\ R_{ij}-w\notin W\bigr].
\label{eq:cost}
\end{equation}
The first term rewards cells the true term can explain. The last two form an \emph{ownership penalty}: a cell whose value is another single weight belongs to one other term only, so the true term never passes through it. This penalty took the $N=100$ instances from $K\approx 200$ to $K=100$. Proposals are ranked by the number of unexplained cells, then by the number of cells zeroed. A one-step lookahead, which scores the residual by its estimated remaining terms plus unexplained cells, is available for hard cases.

\paragraph{Dense matrices: max--min peeling with a residual tie-break.}
Dense matrices have no repeated values. As in the greedy heuristic of~\cite{dufosse2016}, the solver takes the largest threshold $t$ that admits a permutation in $\{R\ge t\}$ (binary search over values), and among those permutations minimises
\begin{equation}
\sum_i \Bigl(\mathbb{1}\bigl[R_{i,P(i)}\neq t\bigr]+\tau\,\frac{R_{i,P(i)}-t}{n\,\max R+1}\Bigr),
\end{equation}
first zeroing the most cells, then leaving the smallest residual sum. A tie-break weight $\tau\in[2,5]$ trades a little zeroing for smaller leftovers; on dense $N=48$ it alone lowered the starting $K$ from 214.5 to 209.5.

\paragraph{Regime detection.} The solver uses only the matrix: the share of nonzero entries whose value repeats is 0.59--0.91 on sparse instances and at most 0.2 on dense ones. The threshold is set at 0.4.

\subsection{Improvement: large neighbourhood search}
\Cref{alg:lns}, a large neighbourhood search~\cite{shaw1998}, improves the best start. A group $S$ of 4--24 terms that share cells is selected, biased towards small weights, and their sum $B=\sum_{k\in S}w_kP_k$ is re-decomposed. Because $B$ is exactly what was removed, every accepted move keeps the decomposition exact. Re-decompositions use randomised max--min or scored peels (in the hybrid configuration, half of them with QAOA proposals) or, when $B$'s support permits enumeration, the exact MILP of \cref{sec:exact}. Equal-size moves are accepted with probability 0.3 so the search can cross plateaus.

\begin{algorithm}[t]
\caption{Large neighbourhood search over an exact decomposition}
\label{alg:lns}
\begin{algorithmic}[1]
\Require exact decomposition $\mathcal{D}$ of $M$; CPU budget
\While{budget remains}
  \State choose a group $S\subseteq\mathcal{D}$ of 4--24 overlapping terms
  \State $B\gets\sum_{(w,P)\in S} wP$
  \State $\mathcal{D}'\gets$ \Call{Redecompose}{$B$} \Comment{randomised peel or exact MILP}
  \If{$|\mathcal{D}'|<|S|$ \textbf{or} ($|\mathcal{D}'|=|S|$ with probability 0.3)}
    \State $\mathcal{D}\gets(\mathcal{D}\setminus S)\cup\mathcal{D}'$ \Comment{still exact}
  \EndIf
\EndWhile
\State \Return the shortest $\mathcal{D}$ seen
\end{algorithmic}
\end{algorithm}

\subsection{Exact models and lower bounds}
\label{sec:exact}
Every term of a decomposition of $B$ is a permutation $P$ inside $\operatorname{supp}(B)$. With $u_P=\min_i B_{i,P(i)}$, the minimum decomposition is
\begin{equation}
\min \sum_P z_P\quad\text{s.t.}\quad \sum_P w_P P=B,\quad 0\le w_P\le u_P z_P,\quad z_P\in\{0,1\},\ w_P\in\mathbb{Z},
\end{equation}
over all support permutations. We solve it with HiGHS~\cite{highs} (MILP) inside LNS and for $N\le 7$. We also solve it with OR-Tools CP-SAT~\cite{ortools}, warm-started from the incumbent, on the small instances that are not already wins. Every instance also receives the bound $K\ge\max(\text{nonzeros in any row or column})$, because each permutation covers one cell per row. This bound holds for real-valued weights, so a result that meets it is \emph{proven optimal}. CP-SAT bounds are added where available; they assume integer weights, so a result that meets only a CP-SAT bound is proven optimal \emph{among integer-weight decompositions}.

\subsection{Block proposals and the QAOA sampler}
\label{sec:blocks}
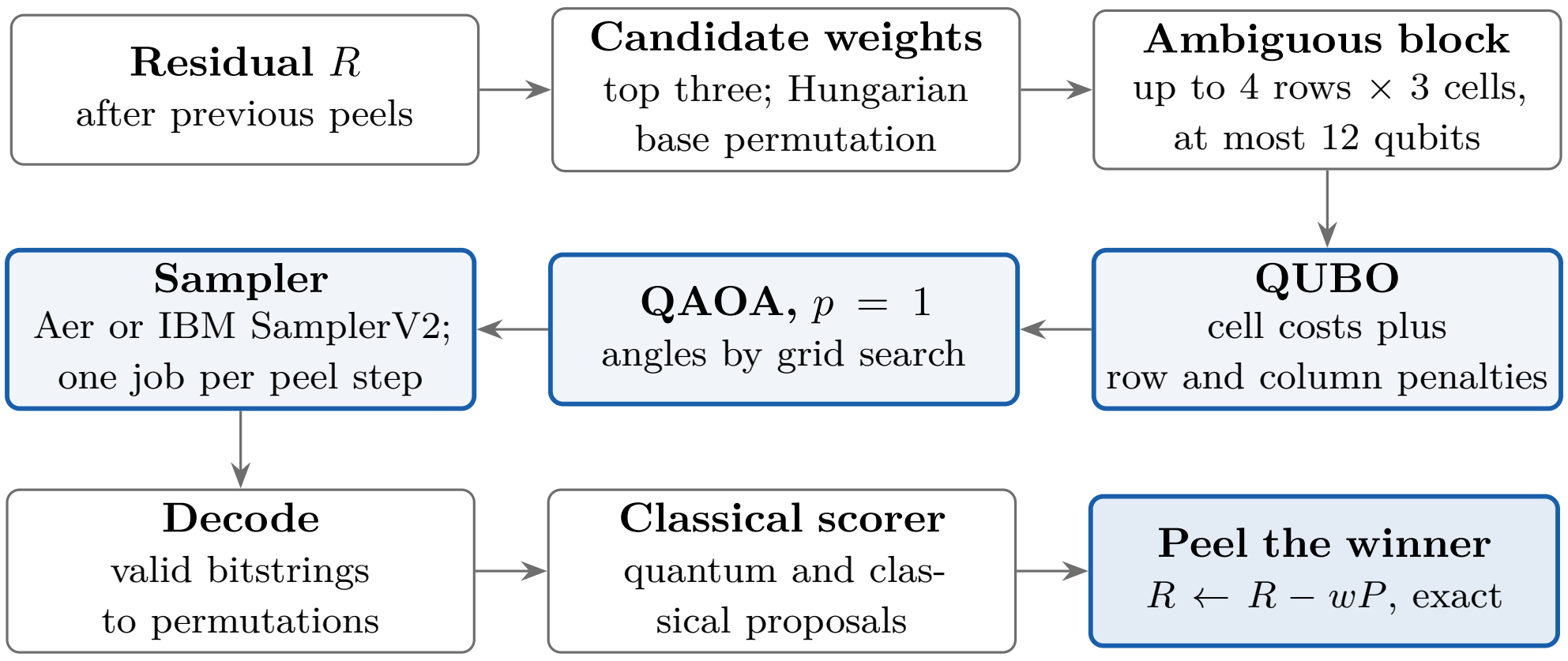
\begin{figure}[t]
\centering
\begin{tikzpicture}[
  font=\small,
  box/.style={draw=boxgray, rounded corners=3pt, align=center, text width=3.7cm, minimum height=1.25cm, inner sep=3pt, line width=0.6pt},
  qbox/.style={box, draw=accent, line width=1.1pt, fill=accent!6},
  outbox/.style={box, draw=accent, line width=1.1pt, fill=accent!12},
  arr/.style={-{Stealth[length=2.2mm]}, draw=boxgray, line width=0.6pt}
]
\node[box] (r) {\textbf{Residual $R$}\\\footnotesize after previous peels};
\node[box, right=0.6cm of r] (w) {\textbf{Candidate weights}\\\footnotesize top three; Hungarian base permutation};
\node[box, right=0.6cm of w] (b) {\textbf{Ambiguous block}\\\footnotesize up to 4 rows $\times$ 3 cells,\\ at most 12 qubits};
\node[qbox, below=0.65cm of b] (qubo) {\textbf{QUBO}\\\footnotesize cell costs plus\\ row and column penalties};
\node[qbox, left=0.6cm of qubo] (qaoa) {\textbf{QAOA, $p=1$}\\\footnotesize angles by grid search};
\node[qbox, left=0.6cm of qaoa] (samp) {\textbf{Sampler}\\\footnotesize Aer or IBM SamplerV2;\\ one job per peel step};
\node[box, below=0.65cm of samp] (dec) {\textbf{Decode}\\\footnotesize valid bitstrings to permutations};
\node[box, right=0.6cm of dec] (sc) {\textbf{Classical scorer}\\\footnotesize quantum and classical proposals};
\node[outbox, right=0.6cm of sc] (pl) {\textbf{Peel the winner}\\\footnotesize $R\leftarrow R-wP$, exact};
\draw[arr] (r) -- (w); \draw[arr] (w) -- (b); \draw[arr] (b) -- (qubo);
\draw[arr] (qubo) -- (qaoa); \draw[arr] (qaoa) -- (samp); \draw[arr] (samp) -- (dec);
\draw[arr] (dec) -- (sc); \draw[arr] (sc) -- (pl);
\end{tikzpicture}
\caption{One peel step with the quantum module. Highlighted boxes run on the quantum backend path; the classical scorer decides which proposal is peeled.}
\label{fig:quantum}
\end{figure}

For a candidate weight, most rows are fixed by cells of zero cost. The rows that the Hungarian solution routes through cells of positive cost form a small assignment block: up to four rows, three cheapest cells each, at most 12 qubits (\cref{fig:quantum}).

\paragraph{Encoding.} One binary variable $x_e$ per allowed cell $e=(i,j)$ in the block. The energy is
\begin{equation}
E(x)=\sum_e c_e x_e + A\sum_{i}\Bigl(\sum_{e\in\text{row } i}x_e-1\Bigr)^2 + A\sum_{j}\Bigl(\sum_{e\in\text{col } j}x_e-1\Bigr)^2,\qquad A=2(\max_e c_e+1).
\end{equation}
Unit tests confirm that every valid assignment's energy equals its block cost and that every invalid bitstring has higher energy.

\paragraph{Circuit and execution.} We use standard QAOA at depth $p=1$: Hadamards, $R_Z$ and $R_{ZZ}$ cost terms, and an $R_X$ mixer. Angles minimise the expected energy on the noiseless simulator over a $3\times3$ grid (cached for repeated blocks) in the main pipeline, and over a $4\times4$ grid in the comparison and hardware runs. All blocks of a peel step are submitted as one job, with one PUB per block, through Qiskit Runtime SamplerV2. Each block receives 256 shots. Valid bitstrings are completed with the fixed rows into full permutations and join the classical proposals.

\paragraph{Safety.} Quantum samples only add candidates. The classical scorer chooses, and peeling keeps every output exact, so hardware noise can cost time but never correctness.

\section{Experimental setup}
All runs use Python~3.11 with numpy~1.26.4, scipy~1.13.1 (HiGHS), qiskit~1.4.6, qiskit-aer~0.15.1, qiskit-ibm-runtime~0.37.0 and OR-Tools~9.10. Budgets are process CPU seconds per instance with one BLAS thread per worker, and any sampler time, including quantum simulation, counts towards the budget. \Cref{tab:budget} lists the budgets.

\paragraph{Main results.} The reported results combine four stages without block proposals: a campaign over all instances; a second dense campaign with the residual tie-break and larger budgets; two targeted rounds at $3\times$ and $5\times$ budget, with new seeds, on instances not yet ahead of the board; and the CP-SAT exact stage on small instances, warm-started from the incumbent.

\paragraph{Hybrid configuration.} For \cref{sec:samplers}, the same pipeline was run with QAOA proposals in every peel step: a campaign over all instances, one targeted round at $3\times$ budget on the 93 instances not yet ahead of the board, and the CP-SAT stage. 13 of that CP-SAT stage's 103 warm starts trace back to solutions from the classical runs.

\begin{table}[t]
\centering
\caption{CPU budget per instance (seconds). For $N\le 7$ the second number is the extra limit for the whole-matrix MILP.}
\label{tab:budget}
\begin{tabular}{@{}lrr@{}}
\toprule
Size & Sparse & Dense \\
\midrule
$N\le 7$ & 30 + 15 & 60 + 30 \\
$8\le N\le 16$ & 30 & 30 \\
$24\le N\le 48$ & 60 & 180 \\
$N=64$ & 90 & 300 \\
$N=100$ & 180 & 420 \\
\bottomrule
\end{tabular}
\end{table}

\paragraph{Comparison set.} We downloaded the QOBLIB-03 best-known solutions and all ten submissions and re-scored all 1{,}263 solutions for $K$ and $\varepsilon$ with our own checker. For each instance we compare against the best \emph{exact} entry, and we report the best approximate entry separately.

\section{Results}

\begin{figure}[t]
\centering
\begin{tikzpicture}
\begin{axis}[
  name=sp, xbar, bar shift=0pt, width=0.46\textwidth, height=9.2cm,
  bar width=5.2pt, xmin=-88, xmax=6,
  ytick={0,...,18}, yticklabels from table={generated/delta_sparse.dat}{label},
  y dir=reverse, yticklabel style={font=\scriptsize},
  xtick={-80,-60,-40,-20,0},
  xticklabel style={font=\scriptsize}, xlabel={\footnotesize change in mean $K$ (\%)},
  title={\small Sparse families}, xmajorgrids, grid style={black!12},
  axis line style={black!40}, tick style={black!40},
  ymin=-0.7, ymax=18.7,
  nodes near coords, nodes near coords style={font=\tiny, anchor=east, xshift=-1pt, text=black!70},
  nodes near coords={\pgfmathprintnumber[fixed,zerofill,precision=1]{\pgfplotspointmeta}},
  point meta=x,
]
\addplot[fill=good!65, draw=good!80] table[x=delta, y=idx] {generated/delta_sparse.dat};
\draw[black!55] (axis cs:0,-0.7) -- (axis cs:0,18.7);
\end{axis}
\begin{axis}[
  at={(sp.south east)}, anchor=south west, xshift=1.7cm,
  xbar, bar shift=0pt, width=0.46\textwidth, height=9.2cm,
  bar width=5.2pt, xmin=-5.5, xmax=5.5,
  ytick={0,...,18}, yticklabels from table={generated/delta_dense.dat}{label},
  y dir=reverse, yticklabel style={font=\scriptsize},
  xticklabel style={font=\scriptsize}, xlabel={\footnotesize change in mean $K$ (\%)},
  title={\small Dense families}, xmajorgrids, grid style={black!12},
  axis line style={black!40}, tick style={black!40},
  ymin=-0.7, ymax=18.7,
  nodes near coords={\pgfmathprintnumber[fixed,zerofill,precision=1,showpos]{\pgfplotspointmeta}},
  nodes near coords style={font=\tiny, text=black!70},
  point meta=x,
]
\addplot[fill=good!65, draw=good!80, restrict x to domain=-100:-0.001,
  nodes near coords style={anchor=east, xshift=-1pt}] table[x=delta, y=idx] {generated/delta_dense.dat};
\addplot[fill=bad!60, draw=bad!80, restrict x to domain=0.001:100,
  nodes near coords style={anchor=west, xshift=1pt}] table[x=delta, y=idx] {generated/delta_dense.dat};
\draw[black!55] (axis cs:0,-0.7) -- (axis cs:0,18.7);
\end{axis}
\end{tikzpicture}
\caption{Change in mean $K$ per family against the best exact QOBLIB entry (negative is better). The panels use different scales: sparse gains reach 65\%, while dense gains are 0.6--4.3\% from $N=7$ upward. Red bars mark the two families where the solver trails (B5\_25, B6\_36).}
\label{fig:results}
\end{figure}
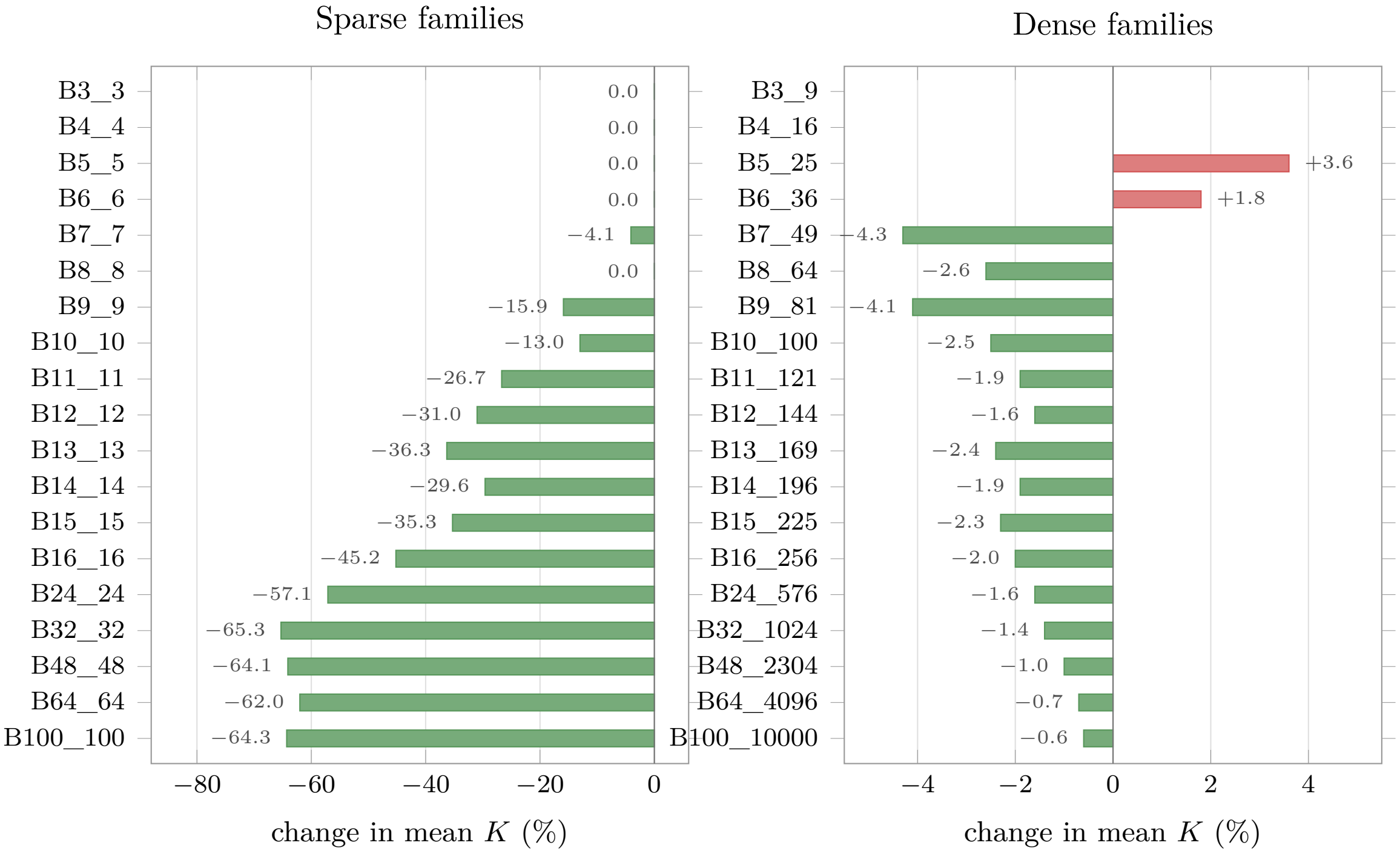

\Cref{fig:results} and \cref{tab:full} (appendix) report the solver against the best exact entry. Per instance, the solver is better on \NBetter{}, tied on \NTie{} and worse on \NWorse{} of \NInst{} instances, so it matches or improves the best exact result on \NAtLeastTie{} (98\%). On mean $K$ it is better in \NFamBetter{} of \NFam{} families, equal in \NFamEqual{} and worse in \NFamWorse{}. \NOpt{} results are proven optimal among integer-weight decompositions: 57 of the 60 sparse instances with $N\le 8$ and all 20 dense $3\times3$ and $4\times4$ instances. \NOptReal{} of them (sparse, $N\le6$) meet the row-count bound and are optimal for real-valued weights too.

\paragraph{Sparse families.} Plain frequent-value peeling reaches $K=N$ on 48 of 50 sparse instances between $N=24$ and $N=100$ in 0.05--12 seconds each, and LNS closes the remaining two. From $N=32$ up, every instance improves on the best exact entry, by 62--65\% in mean $K$ (B100\_100: 100 against 279.9). Since each sparse instance is built from $N$ permutations, $K=N$ is the generator's own size. Going below it would require a decomposition shorter than the one that generated the matrix.

\paragraph{Dense families.} From $N=7$ to $N=100$ the solver improves mean $K$ by 0.6--4.3\% in every family. It trails on B5\_25 and B6\_36, where every best exact entry comes from one submission that solves a binary linear program with Gurobi. The nine remaining losses are five B5\_25 instances (one permutation behind), three B6\_36 instances (one to two behind) and B8\_64\_6 (36 against 35).

\paragraph{Approximate entries.} Approximate entries list a lower $K$ on some instances. For example, a partitioned-QAOA submission reports $K=50$ on B64\_64\_1 at $\varepsilon\approx7\times10^{-6}$, against our exact 64. These entries do not reconstruct the matrix exactly and are therefore not directly comparable.

\section{Do block samplers help? A controlled test}
\label{sec:samplers}

The block-proposal slot (\cref{sec:blocks}) lets any sampler suggest assignments for the ambiguous rows of a peel step. We ask whether a QAOA sampler improves the solver, and whether \emph{any} sampler could. Exhaustive enumeration of every valid block assignment is the ceiling: no sampler can propose more.

\paragraph{Plain peeling.} To isolate the sampler from LNS, we run plain peeling on the 20 sparse instances with $N\in\{64,100\}$. Each arm adds proposals from a different source on identical blocks; the samplers draw 256 shots each (\cref{tab:ablation}). Extra proposals of any kind help a little against no proposals. Exhaustive enumeration gives exactly the same $K$ as the Boltzmann sampler on all 20 instances. QAOA is better than Boltzmann on 2 instances and tied on 18 (Wilcoxon signed-rank~\cite{wilcoxon1945} $p=0.50$), and better than enumeration on 2 and tied on 18. Since enumeration proposes a superset of every sampler's proposals, QAOA's two wins are greedy path effects, not better proposals.

\begin{table}[t]
\centering
\caption{Plain peeling with extra proposals from different sources on the same blocks (sparse instances, 10 per size).}
\label{tab:ablation}
\small
\begin{tabular}{@{}lrrr@{}}
\toprule
Arm & Mean $K$, $N=64$ & Mean $K$, $N=100$ & Mean CPU (s), $N=100$ \\
\midrule
No extra proposals & 65.9 & 103.1 & 17.5\\
QAOA, $p=1$ (Aer) & 64.6 & 100.5 & 36.1\\
Boltzmann sampler (classical) & 64.8 & 100.7 & 18.7\\
Uniform sampler (classical) & 64.8 & 100.7 & 19.3\\
Exact enumeration of the block & 64.8 & 100.7 & 18.0\\
\bottomrule
\end{tabular}

\end{table}

\paragraph{Full pipeline at equal CPU.} \Cref{tab:pipeline} runs the full pipeline on dense $N=16$ and $N=48$ with no block proposals, with QAOA proposals and with exhaustive enumeration, at identical budgets. Enumeration is not significantly better than no proposals (dense 16: 3 better, 2 worse, 5 tied, $p=0.62$; dense 48: 1 better, 9 tied). Over all \NInst{} instances, QAOA in every peel step against no block proposals gives 21 instances better, 42 worse and 312 tied (Wilcoxon $p=0.025$). QAOA proposals won 114 of 19{,}506 start-peel steps (0.6\%), from 831{,}594 simulated circuits. The small loss comes from simulation time taken away from the repair search.

\begin{table}[t]
\centering
\caption{Full pipeline at equal CPU time, mean $K$ over 10 dense instances.}
\label{tab:pipeline}
\small
\begin{tabular}{@{}lrrr@{}}
\toprule
Family (CPU per instance) & Classical only & QAOA proposals & Exact enumeration \\
\midrule
B16\_256 (60 s) & 76.9 & 77.2 & 76.7\\
B48\_2304 (180 s) & 208.0 & 208.0 & 207.9\\
\bottomrule
\end{tabular}

\end{table}

\paragraph{Interpretation.} With at most 12 qubits, a block has at most $2^{12}=4{,}096$ bitstrings. Its valid assignments can be enumerated exhaustively faster than a circuit can be built. Since even exhaustive enumeration does not improve the solver, the supply of proposals is not the bottleneck at this block size: no sampler, quantum or classical, has room to help. Replacing the greedy scorer by a one-step lookahead does not change this either (\cref{sec:blockbench}). Our null result is therefore not evidence for or against QAOA as such: the experiment cannot separate the cases. We hypothesise that a meaningful test would need blocks too large to enumerate, together with a scorer that can exploit better proposals, for example an exact repair on the proposed block; we have not tested this.

\paragraph{Configuration against the board.} Against the best exact entries, the main configuration (no block proposals) scores \NBetter{} better, \NTie{} tied and \NWorse{} worse. The hybrid configuration with QAOA in every peel step scores \HBetter{}, \HTie{} and \HWorse{}. Part of this gap reflects the extra targeted round the main configuration received.

\paragraph{Hardware path.} The QAOA sampler runs through Qiskit Runtime SamplerV2. On \texttt{fake\_marrakesh}, IBM's noise model of a 156-qubit Heron device, the hybrid pipeline solved B16\_16\_6 exactly with $K=16$ using 15 batched jobs. 2.4\% of shots were valid assignments, and no quantum proposal was selected. For comparison, the exact quantum-hardware entry on B16\_16\_6 reports $K=66$; the other exact entries labelled quantum hardware stop at $N=8$.

\section{Block-level sampler benchmark}
\label{sec:blockbench}

\Cref{sec:samplers} measures samplers by their effect on $K$. Here we measure them directly on the blocks they are asked to solve, and ask two questions: does the choice of QAOA mixer matter, and does a scorer that looks one step ahead let better proposals pay off?

\paragraph{Blocks and samplers.} We recorded the ambiguous blocks of plain peeling runs: 60 each from sparse $N=64$ and $N=100$, and 15 each from dense $N=16$ and $N=48$, keeping only blocks with at least two valid assignments. The \BBBlocks{} blocks have \BBQubitsMin--\BBQubitsMax{} qubits and on average \BBMeanValid{} valid assignments (at most \BBMaxValid{}; \BBTwoValid{} blocks have exactly two). For every block we enumerate all valid assignments and their block costs, and record for each source the probability of drawing a valid assignment and an optimal one. The sources are:
\begin{itemize}
\item \emph{QAOA, X mixer}: the circuit of \cref{sec:blocks}, starting from $\lvert+\rangle^{\otimes m}$; row and column constraints enter only through the QUBO penalties.
\item \emph{QAOA, XY mixer}~\cite{hadfield2019,wang2020}: $\exp\bigl(-i\beta(X_kX_l+Y_kY_l)/2\bigr)$ on a ring of the cells of each row, starting from a product of W states, one per row. It preserves ``exactly one cell per row''; columns still rely on the penalty.
\item \emph{Simulated annealing}~\cite{kirkpatrick1983} on the block QUBO: single bit flips, 30 sweeps with geometric cooling, 256 independent runs.
\item Two references: a uniformly random bitstring, and a uniform choice among the valid assignments.
\end{itemize}
QAOA is simulated exactly with a statevector at depths $p\in\{1,2\}$, so its probabilities are exact rather than estimated from shots. Angles minimise the expected normalised energy: a $6\times6$ grid for $p=1$, refined by Nelder--Mead for $p=2$. This angle search is stronger than the $3\times3$ grid used in the main pipeline (\cref{sec:blocks}). No source sees the optimum.

\begin{figure}[htb]
\centering
\begin{tikzpicture}
\begin{axis}[
  xbar, width=0.78\textwidth, height=7.2cm, bar width=5.5pt,
  xmin=0, xmax=112, xlabel={\footnotesize probability over \BBBlocks{} blocks (\%)},
  ytick={0,...,6}, yticklabels from table={generated/block_bench.dat}{label},
  y dir=reverse, yticklabel style={font=\small}, xticklabel style={font=\scriptsize},
  ymin=-0.6, ymax=6.6, xmajorgrids, grid style={black!12},
  axis line style={black!40}, tick style={black!40},
  legend style={font=\scriptsize, at={(0.5,1.02)}, anchor=south, draw=black!25, legend columns=2, column sep=8pt},
  nodes near coords, nodes near coords style={font=\tiny, anchor=west, text=black!70},
  point meta=x,
]
\addplot[fill=accent!25, draw=accent!60] table[x=pvalid, y=idx] {generated/block_bench.dat};
\addplot[fill=accent!80, draw=accent] table[x=popt, y=idx] {generated/block_bench.dat};
\legend{valid assignment, optimal assignment}
\end{axis}
\end{tikzpicture}
\caption{Probability that one draw is a valid, and an optimal, block assignment, averaged over \BBBlocks{} real peel-step blocks (\BBQubitsMin--\BBQubitsMax{} qubits). QAOA values are exact statevector probabilities; annealing is estimated from 256 runs per block.}
\label{fig:blockbench}
\end{figure}
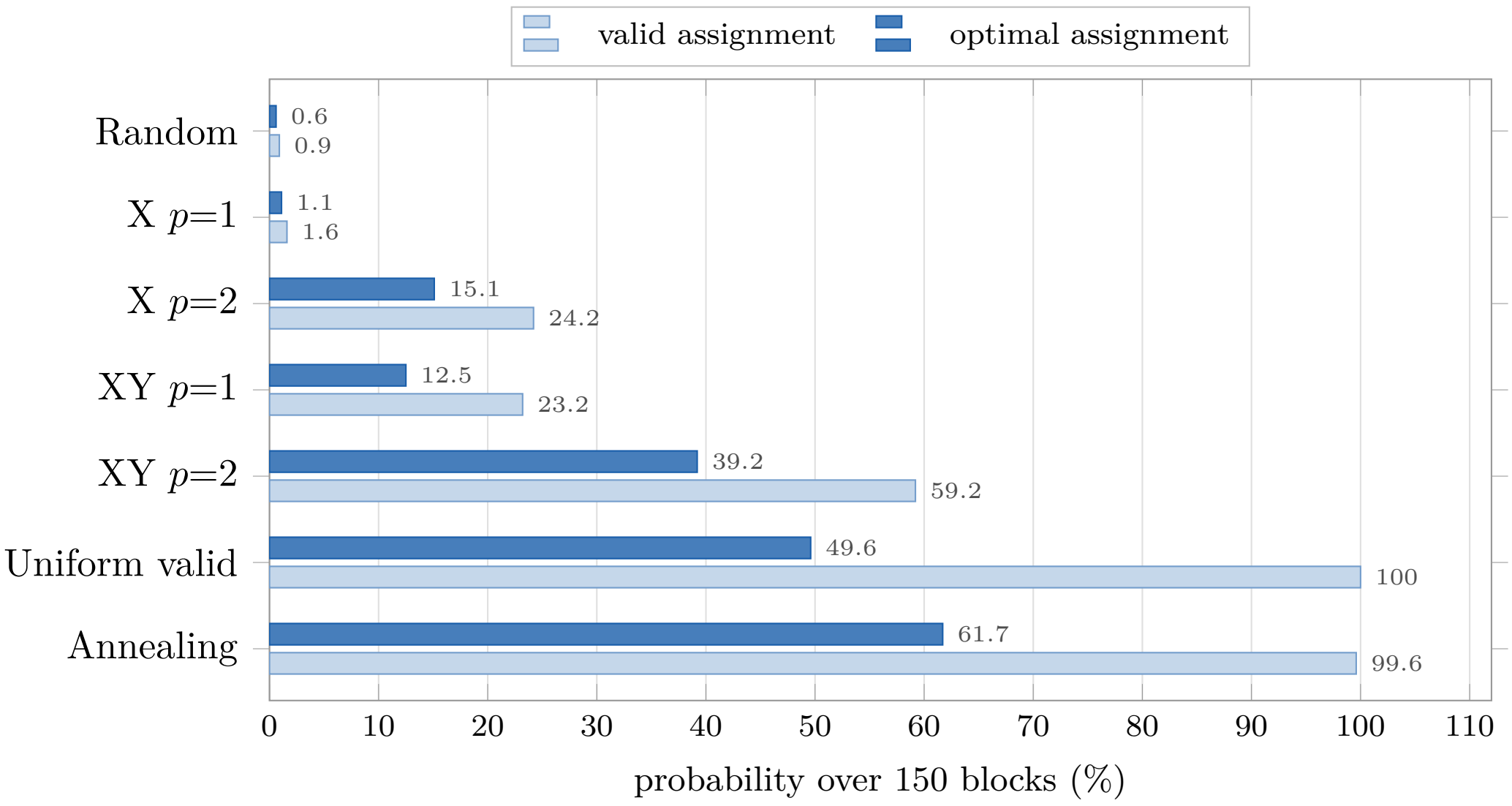

\begin{table}[t]
\centering
\caption{Block-level benchmark: mean probability per draw over \BBBlocks{} blocks. The Boltzmann row is an exact distribution at temperature $0.5$ over the valid assignments and serves as a reference, not as a sampler.}
\label{tab:blockbench}
\small
\begin{tabular}{@{}lrr@{}}
\toprule
Proposal source & $P(\text{valid})$ (\%) & $P(\text{optimal})$ (\%) \\
\midrule
Random bitstring & 0.9 & 0.6 \\
QAOA, X mixer, $p=1$ & 1.6 & 1.1 \\
QAOA, X mixer, $p=2$ & 24.2 & 15.1 \\
QAOA, XY mixer, $p=1$ & 23.2 & 12.5 \\
QAOA, XY mixer, $p=2$ & 59.2 & 39.2 \\
Uniform over valid & 100.0 & 49.6 \\
Simulated annealing & 99.6 & 61.7 \\
Boltzmann, $T=0.5$ (exact) & 100.0 & 98.2 \\
\bottomrule
\end{tabular}

\end{table}

\paragraph{Mixer and sampler results.} \Cref{fig:blockbench} and \cref{tab:blockbench} show the results. The X mixer at depth~1 barely improves on random bitstrings (\BBOptXOne\% against \BBOptRandom\% optimal). The constraint-preserving XY mixer helps markedly: at depth~2 it reaches \BBOptXYTwo\%, and its probability of the optimum is higher than that of the X mixer at depth~1 on all \BBBlocks{} blocks (Wilcoxon $p\approx\BBXYvsXp$) and higher than that of the X mixer at depth~2 on all \BBBlocks{} as well. Yet even XY at depth~2 stays below a uniform choice among valid assignments (\BBOptUniform\%), which is high simply because most blocks have only two or three valid assignments. Simulated annealing reaches \BBOptAnnealing\% and beats XY at depth~2 on \BBAnnVsXYBetter{} of \BBBlocks{} blocks (\BBAnnVsXYWorse{} the other way; $p\approx\BBAnnVsXYp$). It used \BBTimeAnn{}~CPU seconds for all blocks against \BBTimeXYtwo{}~s for XY at depth~2, about $\BBSpeedup\times$ less. The QAOA time includes the per-block angle search, and both totals are measured with a coarse process timer.

\begin{table}[t]
\centering
\caption{Plain peeling with a greedy or a one-step-lookahead scorer, for each block sampler. $\bar K$: mean over \SBInst{} instances (10 each of sparse $N=64$, $100$ and dense $N=16$, $48$). B/T/W: instances where lookahead gives lower, equal and higher $K$ than greedy with the same sampler.}
\label{tab:scorer}
\small
\begin{tabular}{@{}lrrc@{}}
\toprule
Block sampler & $\bar K$ greedy & $\bar K$ lookahead & lookahead B/T/W \\
\midrule
None & 115.25 & 116.50 & 3/30/7 \\
Exhaustive enumeration & 114.55 & 115.22 & 4/31/5 \\
Boltzmann (exact) & 114.55 & 115.53 & 2/30/8 \\
Simulated annealing & 114.55 & 115.22 & 4/31/5 \\
QAOA X, $p=1$ & 115.38 & 115.47 & 3/31/6 \\
QAOA X, $p=2$ & 114.55 & 115.22 & 4/31/5 \\
QAOA XY, $p=1$ & 114.55 & 115.28 & 4/30/6 \\
QAOA XY, $p=2$ & 114.55 & 115.22 & 4/31/5 \\
\bottomrule
\end{tabular}

\end{table}

\paragraph{Does a lookahead scorer change the picture?} \Cref{sec:samplers} finds that better proposals do not help under the greedy scorer. We therefore crossed every sampler with a scorer that looks one step ahead (\cref{tab:scorer}). It does not help. With exhaustive enumeration, simulated annealing, or QAOA at depth~2 with either mixer, lookahead is better than greedy on 4 instances, tied on 31 and worse on 5, and with every sampler its mean $K$ is slightly higher. Across all samplers, including none, it is better on \SBAllBetter{}, tied on \SBAllEqual{} and worse on \SBAllWorse{} of \SBAllPairs{} pairs. Under the greedy scorer, every sampler except QAOA with the X mixer at depth~1 gives the same mean $K$ as exhaustive enumeration (114.55, against 115.25 without block proposals). Once a sampler finds the valid assignments, sampling better does not shorten the decomposition with either scorer.

\paragraph{Summary.} Mixer design matters for QAOA on these constrained blocks: at depth~2 the XY mixer raises the probability of the optimal assignment from \BBOptXTwo\% to \BBOptXYTwo\%, and to more than thirty times the X mixer at depth~1. At 6--12 qubits, however, simulated annealing is both more accurate and much faster, and the end-to-end decomposition is insensitive to the sampler. This is consistent with \cref{sec:samplers}. Whether a quantum sampler could help with blocks beyond exhaustive enumeration and a scorer that can exploit better proposals remains an open hypothesis.

\section{Verification and integrity}
Every decomposition is verified twice: by our integer checker and by the official QOBLIB checker at tolerance~0 (\texttt{check\_birkhoff} version~1.2, built from the QOBLIB repository). All \NInst{} decompositions pass. The solver receives only the matrix and never reads the generating permutations. Our audit of the comparison set found that two of the three hardware entries of the partitioned-QAOA submission (B32\_32\_1 and B64\_64\_1) are approximate rather than exact; the third, B16\_16\_6 with $K=66$, is exact. All seven entries of that submission meet their stated $10^{-5}$ tolerance.

\section{Limitations}
\begin{itemize}
\item The block sampler test uses blocks of at most 12 qubits, which are too small to separate samplers; it says nothing about QAOA at sizes beyond exhaustive enumeration.
\item All quantum results come from simulation: exact statevector and Qiskit Aer simulation, plus one rehearsal under IBM's \texttt{fake\_marrakesh} noise model. No full run on quantum hardware was performed.
\item Each instance was solved in one run with fixed random seeds, so we report no variance across seeds; the targeted rounds re-ran some instances with new seeds and kept the best result.
\item Runtimes are process CPU seconds on a single machine (AMD Ryzen AI~9 HX~370, 12 cores), not wall-clock times, and are not directly comparable with runtimes reported on other hardware.
\item Nine instances trail the best exact entry, and sparse ties at $K=N$ for $9\le N\le16$ are not proven optimal because the row-count bound is weak there.
\item All comparisons are our own, against the QOBLIB record as of 10~December 2026. They use the official checker, but the results become official only once QOBLIB accepts a submission.
\item The sparse instances have planted structure, which our peeling rule exploits through the matrix values alone. Real-world matrices without such structure may behave more like the dense families.
\end{itemize}

\section{Conclusion}
Exact peeling with structure-aware costs, combined with large neighbourhood search and exact models, improves on the best published exact entry for \NBetter{} of the \NInst{} QOBLIB-03 instances and ties \NTie{} (record as of 10~December 2026). \NOptReal{} results are proven optimal, and \NOpt{} are proven optimal among integer-weight decompositions. The ownership penalty is the key ingredient on the sparse families, where it recovers $K=N$ and shrinks decompositions by up to 65\%. Our controlled test shows that adding samples to the ambiguous block of a peel step does not help at the current block size: even exhaustive enumeration leaves the result unchanged, and a one-step lookahead scorer does not change this. At block level, an XY mixer makes QAOA far more accurate than the standard X mixer, but simulated annealing remains more accurate and faster. We hypothesise, but have not tested, that a quantum contribution would require blocks beyond exhaustive enumeration and a scorer able to exploit better proposals. The block-proposal slot, the equal-CPU protocol and the enumeration ceiling give a direct way to test that.

\section*{Data and code availability}
All \NInst{} decompositions were verified with QOBLIB's official checker (\texttt{check\_birkhoff}, tolerance~0). The per-instance solutions will be submitted to QOBLIB and are available from the authors on request. The solver code and the experiment records behind every table and figure are available from the authors on request.

\section*{Acknowledgments}
We thank Shyam Dhamapurkar (MIT World Peace University, Pune) for his thoughtful comments on the manuscript.

\clearpage
\appendix
\section{Per-family results}
\begin{table}[H]
\centering
\caption{Main results against the audited QOBLIB-03 board. $\bar K$: mean over instances. ``Best exact'' and ``Best any'' are the best published exact entry and the best entry within $\varepsilon\le10^{-5}$. B/T/W: instances better, tied and worse than the best exact entry. Opt.: instances proven optimal among integer-weight decompositions (row-count or CP-SAT bound). ``Hybrid'': mean $K$ of the configuration with QAOA in every peel step.}
\label{tab:full}
\small
\begin{tabular}{@{}lrrrrrcrr@{}}
\toprule
Family & Inst. & $\bar K$ ours & $\bar K$ best exact & $\Delta$ (\%) & $\bar K$ best any & B/T/W & Opt. & $\bar K$ hybrid \\
\midrule
\multicolumn{9}{l}{\emph{Sparse families ($N$ generating permutations)}}\\
B3\_3 & 10 & 2.7 & 2.7 & 0.0 & 2.6 & 0/10/0 & 10 & 2.7\\
B4\_4 & 10 & 3.8 & 3.8 & 0.0 & 3.8 & 0/10/0 & 10 & 3.8\\
B5\_5 & 10 & 4.8 & 4.8 & 0.0 & 4.8 & 0/10/0 & 10 & 4.8\\
B6\_6 & 10 & 6.0 & 6.0 & 0.0 & 6.0 & 0/10/0 & 10 & 6.0\\
B7\_7 & 10 & 7.0 & 7.3 & $-$4.1 & 7.3 & 3/7/0 & 7 & 7.0\\
B8\_8 & 10 & 8.0 & 8.0 & 0.0 & 7.9 & 0/10/0 & 10 & 8.0\\
B9\_9 & 10 & 9.0 & 10.7 & $-$15.9 & 10.7 & 2/8/0 & 0 & 9.0\\
B10\_10 & 10 & 10.0 & 11.5 & $-$13.0 & 11.5 & 2/8/0 & 0 & 10.0\\
B11\_11 & 10 & 11.0 & 15.0 & $-$26.7 & 15.0 & 3/7/0 & 0 & 11.0\\
B12\_12 & 10 & 12.0 & 17.4 & $-$31.0 & 17.4 & 2/8/0 & 0 & 12.0\\
B13\_13 & 10 & 13.0 & 20.4 & $-$36.3 & 20.4 & 3/7/0 & 0 & 13.0\\
B14\_14 & 10 & 14.0 & 19.9 & $-$29.6 & 19.9 & 4/6/0 & 0 & 14.0\\
B15\_15 & 10 & 15.0 & 23.2 & $-$35.3 & 23.2 & 3/7/0 & 0 & 15.0\\
B16\_16 & 10 & 16.0 & 29.2 & $-$45.2 & 29.2 & 5/5/0 & 0 & 16.0\\
B24\_24 & 10 & 24.0 & 55.9 & $-$57.1 & 55.9 & 8/2/0 & 0 & 24.0\\
B32\_32 & 10 & 32.0 & 92.1 & $-$65.3 & 86.8 & 10/0/0 & 0 & 32.0\\
B48\_48 & 10 & 48.0 & 133.8 & $-$64.1 & 133.8 & 10/0/0 & 0 & 48.0\\
B64\_64 & 10 & 64.0 & 168.2 & $-$62.0 & 156.3 & 10/0/0 & 0 & 64.0\\
B100\_100 & 10 & 100.0 & 279.9 & $-$64.3 & 257.6 & 10/0/0 & 0 & 100.0\\
\midrule
\multicolumn{9}{l}{\emph{Dense families ($N^2$ generating permutations)}}\\
B3\_9 & 10 & 4.5 & 4.5 & 0.0 & 4.4 & 0/10/0 & 10 & 4.5\\
B4\_16 & 10 & 9.6 & 9.6 & 0.0 & 8.9 & 0/10/0 & 10 & 9.6\\
B5\_25 & 10 & 14.4 & 13.9 & +3.6 & 13.7 & 0/5/5 & 0 & 14.4\\
B6\_36 & 10 & 22.1 & 21.7 & +1.8 & 19.8 & 1/6/3 & 0 & 21.9\\
B7\_49 & 10 & 28.6 & 29.9 & $-$4.3 & 22.0 & 8/2/0 & 0 & 28.9\\
B8\_64 & 10 & 34.2 & 35.1 & $-$2.6 & 25.4 & 7/2/1 & 0 & 34.3\\
B9\_81 & 10 & 37.9 & 39.5 & $-$4.1 & 39.5 & 10/0/0 & 0 & 38.3\\
B10\_100 & 10 & 51.4 & 52.7 & $-$2.5 & 52.7 & 9/1/0 & 0 & 52.0\\
B11\_121 & 10 & 55.9 & 57.0 & $-$1.9 & 57.0 & 8/2/0 & 0 & 56.1\\
B12\_144 & 10 & 60.6 & 61.6 & $-$1.6 & 61.6 & 8/2/0 & 0 & 60.5\\
B13\_169 & 10 & 64.9 & 66.5 & $-$2.4 & 66.5 & 10/0/0 & 0 & 65.0\\
B14\_196 & 10 & 68.8 & 70.1 & $-$1.9 & 70.1 & 8/2/0 & 0 & 69.3\\
B15\_225 & 10 & 72.2 & 73.9 & $-$2.3 & 73.9 & 10/0/0 & 0 & 72.9\\
B16\_256 & 10 & 76.6 & 78.2 & $-$2.0 & 78.2 & 9/1/0 & 0 & 77.2\\
B24\_576 & 10 & 103.5 & 105.2 & $-$1.6 & 105.2 & 10/0/0 & 0 & 103.3\\
B32\_1024 & 10 & 156.7 & 158.9 & $-$1.4 & 158.9 & 10/0/0 & 0 & 157.0\\
B48\_2304 & 10 & 208.0 & 210.1 & $-$1.0 & 210.1 & 10/0/0 & 0 & 208.0\\
B64\_4096 & 10 & 252.9 & 254.7 & $-$0.7 & 254.7 & 9/1/0 & 0 & 252.7\\
B100\_10000 & 5 & 421.4 & 423.8 & $-$0.6 & 423.8 & 4/1/0 & 0 & 422.0\\
\bottomrule
\end{tabular}

\end{table}

\end{document}